\documentclass[12pt,english]{article}
\usepackage[T1]{fontenc}
\usepackage[latin9]{inputenc}
\usepackage[x11names]{xcolor}
\usepackage{babel}
\usepackage{array}
\usepackage{float}
\usepackage{booktabs}
\usepackage{multirow}
\usepackage{makecell}
\usepackage{varwidth}
\usepackage[normalem]{ulem}
\usepackage{amsbsy}
\usepackage{amstext}
\usepackage{comment}
\usepackage{graphicx}
\usepackage{subcaption} % Required for side-by-side subfigures
\usepackage[a4paper]{geometry}
\usepackage{fancyhdr}
\usepackage{rotating}
\usepackage{setspace}
\usepackage{esint}
\usepackage[numbers,sort&compress]{natbib}
\PassOptionsToPackage{normalem}{ulem}
\usepackage{xr-hyper} 
\usepackage[bookmarks=true,bookmarksnumbered=false,bookmarksopen=false,
 breaklinks=false,pdfborder={0 0 0},pdfborderstyle={},backref=false,colorlinks=false]
 {hyperref}
\hypersetup{
 pdfauthor={}}

\makeatletter

\usepackage{times}

\date{}
\renewcommand{\@openbib@code}{\setlength{\itemsep}{-1pt}}

\renewcommand{\subsectionmark}[1]{}

\usepackage[compact]{titlesec}
\titleformat{\section}{\LARGE \bfseries}{\thesection}{1em}{}
\titleformat{\subsection}{\large \bfseries}{\thesubsection}{1em}{}
\makeatother

\begin{document}
\global\long\def\d{\mathrm{d}}%
\global\long\def\boltzmann{k}%

\global\long\def\chains{N_{0}}%
\global\long\def\SClen{L_{MS}}%
\global\long\def\reflen{L}%
\global\long\def\refdiam{D}%
\global\long\def\curlen{l}%
\global\long\def\curdiam{d}%

\global\long\def\defgradT{\mathbf{F}}%
\global\long\def\xh{\hat{\mathbf{x}}}%
\global\long\def\yh{\hat{\mathbf{y}}}%
\global\long\def\zh{\hat{\mathbf{z}}}%

\global\long\def\stress{\sigma}%
\global\long\def\E{E}%
\global\long\def\hconst{h}%

\global\long\def\energy{\psi}%
\global\long\def\energyb{\psi^{\left(b\right)}}%
\global\long\def\energyn{\psi^{\left(n\right)}}%

\global\long\def\defgradTeb{\mathbf{F}_{e}^{(b)}}%
\global\long\def\defgradTpb{\mathbf{F}_{p}^{(b)}}%
\global\long\def\defgradTen{\mathbf{F}_{e}^{(n)}}%

\global\long\def\yieldstress{\stress_{y}}%
\global\long\def\yieldsurface{f}%
\global\long\def\yieldstressf{\mu_{y}}%

\global\long\def\stretcheb{\lambda_{e}^{\left(b\right)}}%
\global\long\def\stretchpb{\lambda_{p}^{\left(b\right)}}%
\global\long\def\stretchen{\lambda_{e}^{\left(n\right)}}%

\global\long\def\stretchs{\lambda_{s}}%
\global\long\def\stretchl{\lambda_{l}}%
\global\long\def\stretch{\lambda}%

\global\long\def\stressb{\sigma^{\left(b\right)}}%
\global\long\def\stressn{\sigma^{\left(n\right)}}%

\global\long\def\plastic{\gamma}%
\global\long\def\chainTref{\mathbf{R}}%
\global\long\def\chainlenref{R}%
\global\long\def\dirTref{\hat{\mathbf{R}}}%

\global\long\def\chainTcur{\mathbf{r}}%
\global\long\def\chainlencur{r}%
\global\long\def\dirTcur{\hat{\mathbf{r}}}%

\global\long\def\links{n}%
\global\long\def\contourlen{L_{c}}%
\global\long\def\rat{\rho}%

\global\long\def\lang{\beta}%
\global\long\def\stressc{\sigma_c}%
%\global\long\def\stressTn{\boldsymbol{\sigma}^{\left(n\right)}}%
\global\long\def\pressure{p}%
\global\long\def\pani{p_f}%
\global\long\def\odf{\rho_\theta}%
\global\long\def\odfpar{b}%

\global\long\def\alphaT{\alpha_{T}}%
\global\long\def\lambdaT{\lambda_{T}}
\global\long\def\stretchS{\lambda_{S}}
\global\long\def\alphaStar{\alpha^{*}}%
\global\long\def\lambdaStar{\lambda^{*}}%
\global\long\def\TrueStrain{\epsilon_{T}}%

\title{\vspace{-80pt}Spider silk fibers: A unified micromechanical framework across molecular alignments and species}
\author{Renata Oliv\'{e}$^{\footnotesize{a}}$, Jos\'{e} P\'{e}rez-Riguero$^{\footnotesize{b,c,d,e}}$,\\
Gustavo Victor Guinea$^{\footnotesize{b,c,d,e}}$, and Noy Cohen$^{\footnotesize{a,}} \footnote{e-mail address: noyco@technion.ac.il}\,\,$
\\
$^{a}${\footnotesize{Department of Materials Science and Engineering, Technion  - Israel Institute of Technology, Haifa 3200003, Israel}}\\
$^{b}${\footnotesize{Center for Biomedical Technology (CTB), Universidad Polit\'ecnica de Madrid, Pozuelo de Alarc\'on, 28223 Madrid, Spain}}\\
$^{c}${\footnotesize{Departamento de Ciencia de Materiales, Universidad Polit\'ecnica de Madrid. 28049 Madrid, Spain}}\\
$^{d}${\footnotesize{Biomedical Research Networking Center in Bioengineering, Biomaterials and Nanomedicine (CIBER-BBN),}}\\
{\footnotesize{Instituto de Salud Carlos III, Spain}}\\
$^{e}${\footnotesize{Biomaterials and Regenerative Medicine Group, Instituto de Investigaci\'on Sanitaria del Hospital Cl\'inico}}\\
{\footnotesize{San Carlos (IdISSC), Madrid, Spain}}}

\maketitle
\begin{abstract}
Major ampullate spider silk fibers exhibit outstanding mechanical properties, yet understanding the structure-property relationships remains challenging due to significant mechanical variability across species and processing conditions. 
Here, we develop a unified, microscopically motivated constitutive framework that captures the uniaxial tensile response of spider silk across molecular alignments and species diversity. 
The macroscopic response is decoupled into two parallel mechanisms: an elasto-plastic network, representing the distortion and dissociation of intermolecular hydrogen bonds, and an entropic network, governed by non-Gaussian stretching of amorphous polypeptide chains. 
Chain-level behavior is mapped to the continuum using a micro-sphere integration scheme accounting for referential chain orientation. 
The framework is validated against extensive experimental data across eleven species and diverse alignment states. 
The model agrees with experimental data and reveals how processing and evolutionary adaptations modulate microstructural parameters, including intermolecular bond density, chain alignment, and initial chain stretch.
This framework provides a predictive foundation for designing bioinspired fibers with tailored mechanical properties. 
\end{abstract}


\section{Introduction}
Major ampullate silk (MAS; dragline spider silk) is one of the most remarkable natural materials, exhibiting exceptional low density, high tensile strength, extensibility, and fracture toughness \citep{voll00RMB,roem&sche08Prion,du&etal11AFM}. 
These properties stem from its hierarchical microstructure, formed by the self-assembly of specialized structural proteins (spidroins) into a semi-crystalline composite network \citep{xu&etal14S,Sponner2007,Hong2025,pere&etal21Molecules,voll&knig01Nature}.
At the molecular scale, the silk network functions as a nanoscale composite, comprising an elastic matrix of glycine-rich chains that is reinforced by stiff, alanine-rich $\beta$-sheet nanocrystals which effectively serve as cross-links \citep{bout&blac10JEB,kete&beuh10JRSI,tara&bueh12JOM,pere&etal21Molecules,Wang&etal22JMS,Yovel2026}.

\citet{Nova2010} carried out mesoscale simulations informed by atomistic calculations to show that the semi-amorphous domains govern the response at small and intermediate deformations. The initial stiff response stems from hydrogen-bonded structures, the yield point corresponds to the rupture of these hydrogen bonds, and the subsequent unraveling of the chains provides the large extensibility of the silk \cite{Nova2010,Olive2024,Olive2026}. 
The nanocrystals, owing to their nanoscale confinement, act as stiff and strong cross-links that govern the large-deformation response and the strength \cite{Nova2010}.
Moreover, the atomistic simulations of \citet{Bratzel2012} have shown that the surrounding semi-amorphous strands straighten, align, and partially transform into $\beta$-sheets under load, thereby protecting the crystals from direct loading.

When a silk fiber is subjected to uniaxial extension, the mechanical response unfolds through a series of sequential deformation mechanisms. 
In the initial regime, deformation is governed primarily by the reversible distortion of intermolecular hydrogen bonds within the amorphous matrix, producing the characteristic linear elastic response.
The majority of the hydrogen bonds dissociate at a critical (yield) stress, at which point the load is abruptly transferred to the polypeptide chains \cite{term94MM}. 
In turn, intramolecular $\beta$-sheets dissociate, thereby extending the contour length of the polypeptide chains to provide additional extensibility \cite{du&etal06BJ,du&etal11AFM,Olive2024,kete&etal10NM,gosl&etal84Nature,yarg&etal18NRM}.
In addition, intermolecular nanocrystalline domains can progressively rotate to align along the fiber axis \citep{madr&etal16SR,plaz&etal12SM,cohen2025modeling}. 
In terms of the stress-strain response, this effect is captured by a plateau-like post-yield response.
Additional deformation is enabled by the entropic stretching of the chains up to rupture \cite{Olive2024,Olive2026}.
Although recent works hypothesize that rupture originates from the breaking of the intermolecular crystalline (stacked $\beta$-sheet) domains or the scission of polypeptide chains \cite{du&etal11AFM,cohen23JMPS,Olive2024}, the underlying rupture mechanisms remain largely unclear.

A major difficulty in extracting structure-property relations from spider silk is its pronounced mechanical variability. 
Large differences are observed not only between species, but also among fibers spun by the same individual \cite{Madsen1999,dunaway1995tensile}.
This variability is widely considered an evolutionary adaptation to immediate ecological requirements of the spider.
However, from an engineering and characterization perspective, it poses a significant challenge \cite{dunaway1995tensile}. 

Large-scale efforts such as the Silkome project have begun to map sequence, structure, and mechanical properties across hundreds of spider species in order to fully characterize the silk fibers \cite{arak&etal22SA}.
More recently, machine-learning and generative approaches have been used to explore sequence-property relations and the design of new spidroin sequences \cite{Lu2023,lu2024generative}.
These approaches lend themselves to mechanical standardization strategies, which can provide a general unified framework that enables one to understand the response of fibers under different pre-stretches and across species \cite{kete&beuh10JRSI,kete&etal10NM,fazi&etal22JMPS,Olive2024,Olive2025,Olive2026}.

A global baseline that can be used to facilitate comparison between species and fibers under different pre-stretches is the maximum supercontracted (MS) state, which is achieved when an unconstrained silk fiber is immersed in water.
As water diffuses into the silk network, the fiber undergoes a large reduction in length of up to $60\%$ \cite{work77TRJ,plaz&etal06JPS}.
The supercontracted state can be recovered independently of previous loading history, and is therefore the ideal candidate for comparison \cite{PerezRigueiro2003,gosl&etal84Nature,cohe&eise22PRL,cohe&etal21BMM}.

Starting from this ground state, which is experimentally simple to achieve, controlled wet-stretching, followed by drying under tension at constant stretch, yields fibers with reproducible mechanical behavior and provides a quantitative description of intraspecific variability through an alignment parameter \cite{plaz&etal12SM}.
The macroscopic deformation imposed on a spider silk fiber provides a practical control variable for its internal alignment, governing not only its mechanical response, but also the organization of its underlying microstructure \cite{cohe&etal21BMM,cohen23JMPS}. 

Three distinct and related fiber alignment parameters can be defined to describe the overall response. 
For fibers of a given species, the engineering alignment parameter $\alpha$ quantifies the extension imposed relative to the maximum supercontracted length, while the true alignment parameter $\alphaT$ describes the shift in strain required to achieve the same large strain and lock-up response \cite{elic&etal09BMM,madr&etal16SR}.
\citet{madr&etal16SR} further introduced a species-dependent interspecific offset and a general true alignment parameter capable of describing fibers from different Entelegynae species within a common true stress-true strain framework.

The Spider Silk Standardization Initiative (S3I) subsequently employed this interspecific comparison by defining the $\alphaStar$ parameter from the true stress-true strain curve of a maximum supercontracted fiber relative to a reference curve from \textit{Argiope aurantia} \cite{garrote2020application,Blamires2023}.

Thus, $\alphaT$ describes the mechanical state of a fiber relative to the MS state of its own species, whereas the S3I parameter $\alphaStar$ captures the offset of that species MS state relative to the \textit{A. aurantia} reference.
The experimentally defined alignment shifts provide a direct bridge between controlled mechanical states and physically interpretable constitutive variables.

Building on recent microscopically motivated models of deformation, failure, plasticity, and spinning-condition effects \cite{Olive2024,Olive2025,Olive2026}, in this contribution we develop a unified framework that sheds light on the relations between the microstructure and the macroscopic behavior, and enables us to compare the constitutive responses of silk fibers under different alignment states and across spider species.
The experimentally observed variability is captured through the coupled response of elasto-plastic and entropic deformation mechanisms. 
The proposed model maintains a clear correspondence with the $\alpha$-based and S3I standardization framework.
 
The paper is organized as follows: first, the pertinent quantities $\alpha$, $\alphaT$, and $\alphaStar$ are defined and related to the fiber stretch. 
Next, the micro-mechanical model is developed. 
In Section 4, we fit our model to a variety of stress-stretch curves for fibers under different alignments and across species.
Lastly, the conclusions are summarized and future prospects are discussed.

\section{A unified framework for silk fibers}

\begin{figure}
    \begin{centering}
        \includegraphics[width=10cm,keepaspectratio]{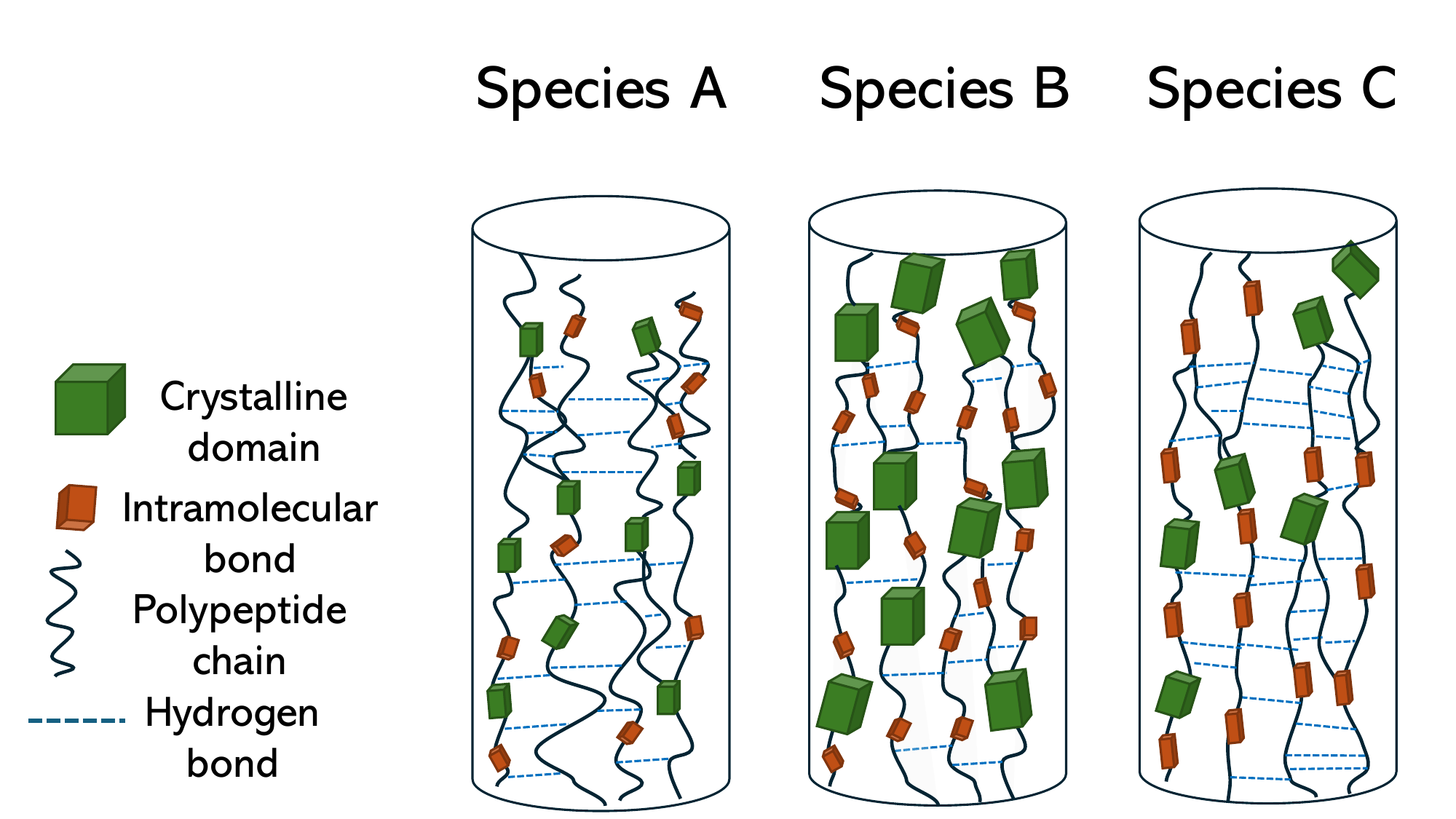}
    \par\end{centering}
    \centering{}
    \caption{Schematic illustration of microstructural diversity across spider species: fibers with different  crystallinities, polypeptide chain lengths, and density of intermolecular and intramolecular bonds.}
    \label{fig:microstructural_diversity}
\end{figure}

The response of silk fibers highly depends on the spider species and the alignment of the polypeptide chains \cite{elic&etal09BMM,plaz&etal12SM,Olive2025,elic&etal11JMBBM,Jenkins2009,liu&etal05NM}.
Specifically, different spider species produce silk fibers with various polypeptide sequences that result in microstructures characterized by a range of crystallinities, polypeptide chain lengths, and density of intermolecular and intramolecular bonds \citep{arak&etal22SA,gosl&etal99JEB,tara&bueh12JOM,Simmons1996,beek&etal02PNAS,Swanson2005} (see Fig. \ref{fig:microstructural_diversity}).

\begin{figure}[t]
    \centering
     \centering
    (a)\includegraphics[width=0.9\textwidth]{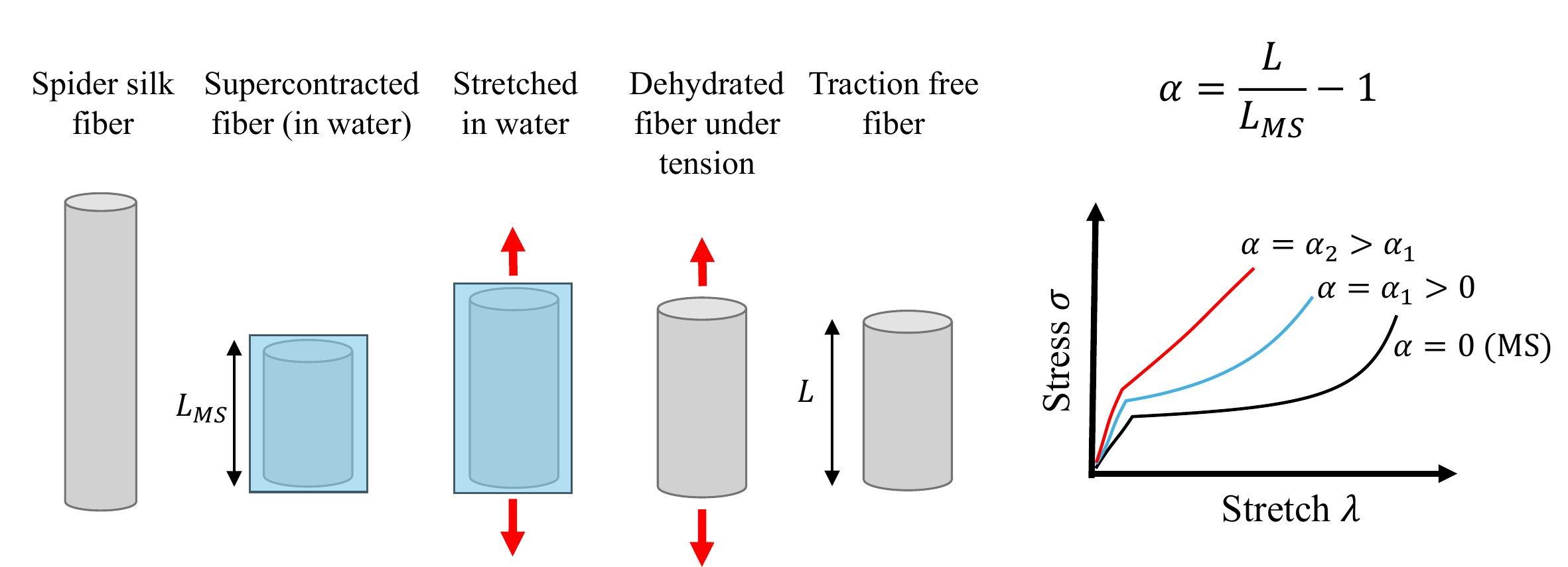}\\
    \vspace{2em}
    (b)\includegraphics[height=5cm,keepaspectratio]{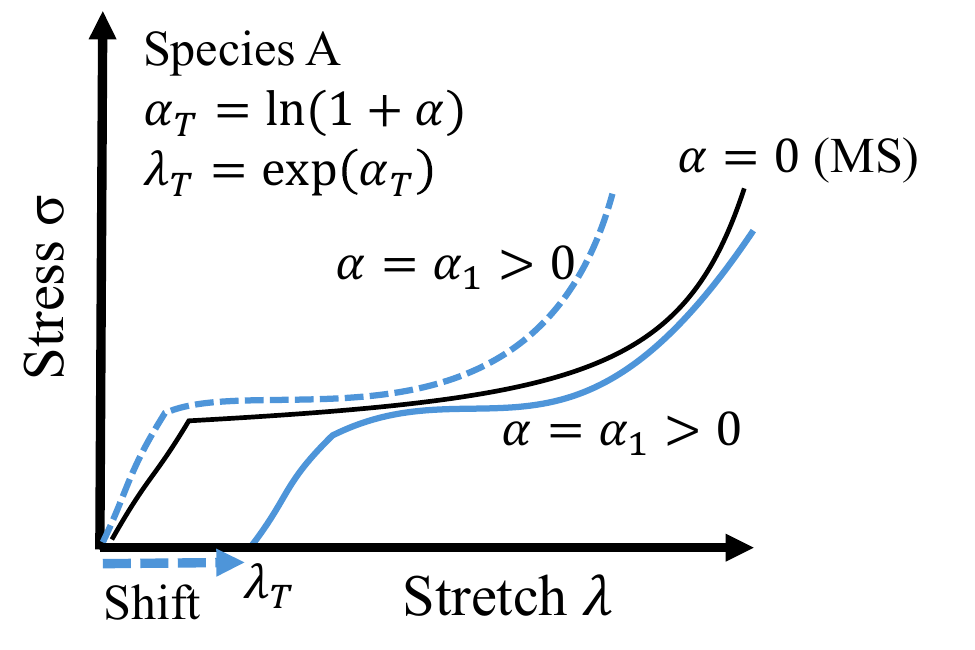}
    (c)\includegraphics[height=5cm,keepaspectratio]{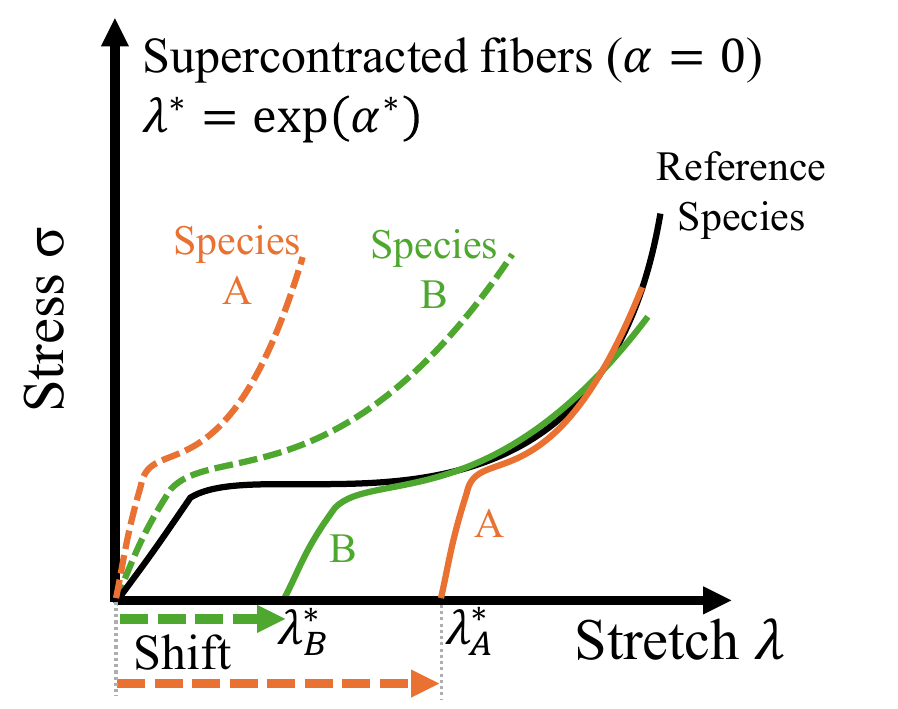}
    \caption{Unified alignment parameters: (a) alignment parameter $\alpha$ due to pre-processing, (b) true alignment parameter $\alphaT$ and stretch $\lambdaT$ and (c) the interspecific alignment parameter $\alphaStar$ and stretch $\lambdaStar$.}
    \label{fig:alpha_definition}
\end{figure}

With the aim of providing a generalized and uniform framework that enables one to characterize the response of silk fibers from spiders across species and microstructural arrangements, recent works proposed three key alignment parameters \cite{plaz&etal12SM,madr&etal16SR,garrote2020application,Blamires2023}:
\begin{enumerate}
    \item  As discussed in the work of \citet{plaz&etal12SM}, the alignment of the fiber can be controlled through a procedure that includes super-contraction, wet stretching, and dehydration. 
    First, the fiber is immersed in water and allowed to super-contract to establish a ground state. The supercontracted length is denoted $\SClen$. 
    Next, the fiber is stretched and dehydrated at a constant length. 
    This fixes the orientation and alignment of the polypeptide chains. 
    The load is removed and the fiber relaxes to a traction free state with a length $\reflen$. 
    The process is illustrated in Fig. \ref{fig:alpha_definition}a.
    The alignment parameter is defined as 
    \begin{equation} 
        \alpha = \frac{\reflen}{\SClen}-1.
        \label{eq:alpha} 
    \end{equation} 
    Note that in the supercontracted state $\alpha=0$.
    \item Experiments have shown that fibers with different $\alpha$ values typically reach the same lock-up length \cite{madr&etal16SR,Blamires2023}. 
    This suggests that a key true alignment parameter, defined via
    \begin{equation} 
        \alphaT = \ln(1+\alpha),
        \label{eq:alphaT}
    \end{equation}
    can be used to "shift" the initial true strain at zero stress and characterize the starting point of the fibers. 
    In this work, we define the true alignment stretch
    \begin{equation} 
        \lambdaT = \exp(\alphaT) = \frac{\reflen}{\SClen},
        \label{eq:stretchT}
    \end{equation}
    and illustrate the shift in the stress-stretch curve of a fiber from species A at different $\alpha$ parameters in Fig. \ref{fig:alpha_definition}b.
    \item Silk fibers retrieved from different species exhibit the same stress-stretch trend. 
    However, due to varying protein sequences and, consequently, microstructures, key quantities such as the yield stress and the strain at break differ.
    \citet{garrote2020application} and \citet{Blamires2023} proposed a standardization metric, typically denoted by $\alphaStar$ and termed interspecific alignment parameter, that characterizes the ground supercontracted state of silk fibers with respect to a reference fiber (obtained from \textit{Argiope aurantia}).
    In this work, we define the interspecific alignment stretch
    \begin{equation} 
        \lambdaStar = \exp(\alphaStar),
        \label{eq:stretchStar}
    \end{equation}
    which is the multiplicative stretch factor corresponding to the true-strain shift $\alphaStar$ required to align the large-strain response of a given species with the maximum-supercontracted \textit{A. aurantia} reference response.
   This results in stress-stretch curves that are shifted such that all fibers achieve a roughly uniform lock-up stretch, as illustrated in Fig. \ref{fig:alpha_definition}c.
\end{enumerate}

These three alignment parameters work exceptionally well in the classification and standardization of tensile data.
To better understand the microstructural differences among silk fibers, a predictive framework capturing the underlying mechanisms that govern deformation is required. 
In the next section, we build on the work of \citet{Olive2026} to formulate an energy-based, microscopically motivated framework that delineates the relations between microstructure and macroscopic response.
Specifically, the proposed model can be used to quantify the differences in structure between fibers that undergo wet stretching and dehydration or fibers retrieved from different spider species. 

\section{Micro-mechanical framework}
The microscopically motivated multi-scale model of \citet{Olive2026} focused on the microstructural changes induced by cyclic loading and hysteresis in supercontracted spider silk fibers, characterized by a random orientation and uniform distribution of polypeptide chains.
In this contribution, we build on that model and extend it to silk fibers with varying degrees of chain alignment and across species. 
Specifically, the present framework (1) accounts for the anisotropic orientation of the chains through a referential orientation distribution function, (2) accounts for the residual stress that develops in aligned fibers during wet-stretching and drying under tension, (3) relates the model parameters to the alignment parameter $\alpha$ through relations anchored at the MS state, which enable the prediction of the response at different alignment states, and (4) establishes a direct correspondence between the standardization parameters $\alpha$, $\alphaT$, and $\alphaStar$ and the microstructural parameters of the model.

\subsection{Kinematics}
We begin by considering a dry spider silk fiber with $\chains$ polypeptide chains per unit referential volume subjected to uniaxial extension.
In the undeformed traction free state, the fiber has a length $\reflen$ and a diameter $\refdiam$.
Next, the fiber is stretched to a length $\curlen=\stretch\reflen$. 
Following experimental observations, we assume the fiber is incompressible \cite{guin&etal06Biomacromolecules} and accordingly the deformed diameter is $\curdiam=\refdiam/\sqrt{\stretch}$. 

To characterize the deformation, we define a coordinate system $\{ \mathbf{\hat{x}}, \mathbf{\hat{y}}, \mathbf{\hat{z}} \}$, with $\mathbf{\hat{x}}$ denoting the fiber direction.
Consequently, the deformation gradient tensor is
\begin{equation}
    \defgradT = \lambda \xh \otimes \xh + \frac{1}{\sqrt{\lambda}} \left( \yh \otimes \yh + \zh 
    \otimes \zh \right).
    \label{eq:uniaxial_F}
\end{equation}
Note that due to the incompressibility, the volumetric deformation $J = \det(\defgradT) = 1$.
\begin{figure}
    \centering
    \includegraphics[width=0.6\linewidth]{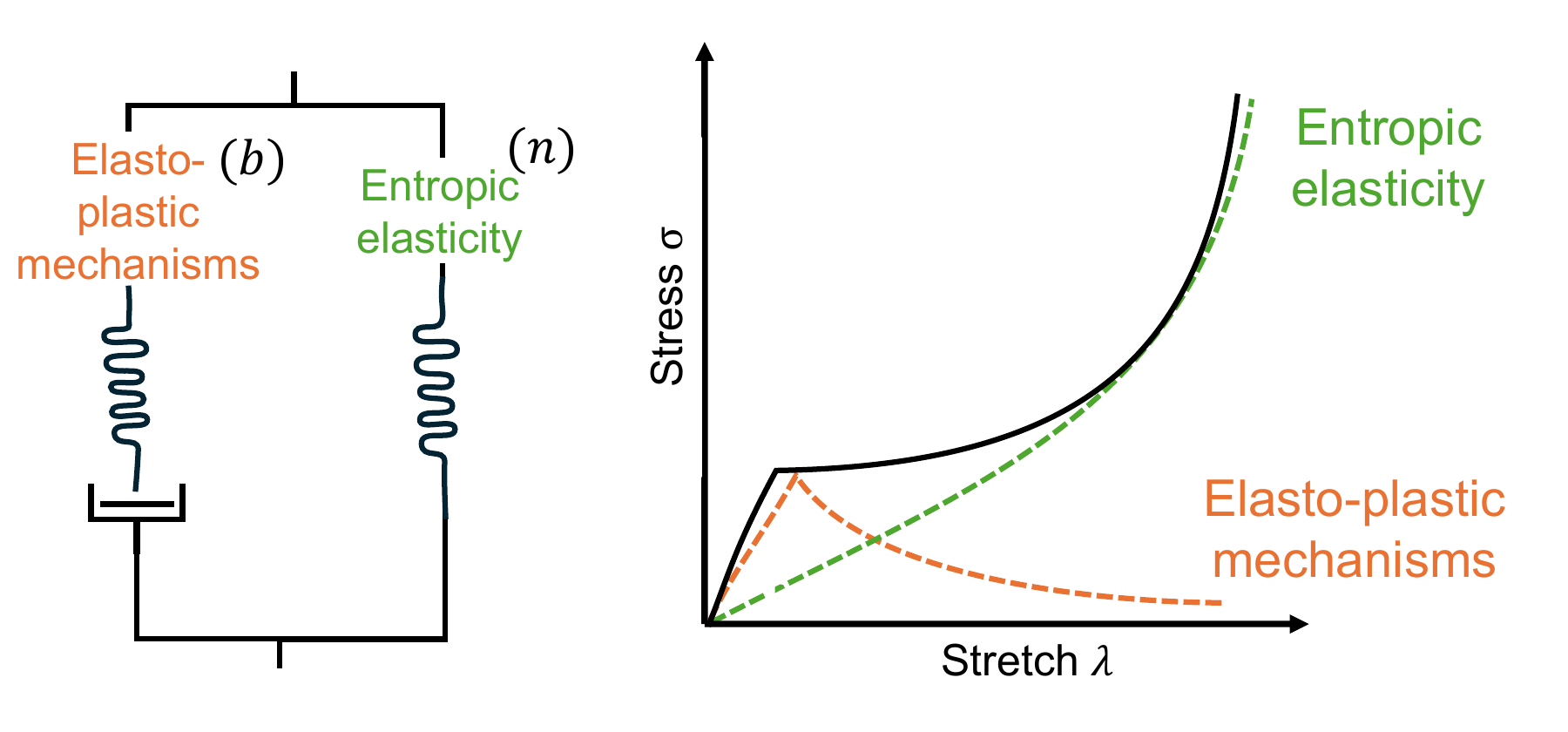}
    \caption{Schematic decomposition of the macroscopic mechanical response of spider silk fibers, modeled as two spring networks connected in parallel.}
    \label{fig:elastoplasticmech}
\end{figure}
In the following, we employ the work of \citet{Olive2026} and decompose the overall macroscopic response of the glassy fiber into two contributions, as illustrated in Fig.  \ref{fig:elastoplasticmech}: (1) an  elasto-plastic network of intermolecular bonds that distort and dissociate and (2) an elastic network of polypeptide chains that deform entropically. 
Accordingly, we write the deformation gradient $\defgradT = \defgradTeb\defgradTpb = \defgradTen$, where the superscripts ($b$) and ($n$) denote the first and the second networks, respectively.
In the first network, the subscripts $e$ and $p$ denote the elastic and the plastic parts of the deformation, respectively.
Consequently, the loading stretch can be written as $\stretch=\stretcheb\stretchpb=\stretchen$.

The above decomposition directly leads to the decoupling of the total free energy
\begin{equation}
    \energy\left(\stretch,\stretcheb, 
    \stretchen\right) = 
    \energyb \left(\stretcheb\right) +
    \energyn\left(\stretchen\right) - 
    \pani \ln \left(\stretch \right)
    \label{eq:energy}
\end{equation}
where  $\pani$ is a residual stress that develops during the wet-stretching and dehydration process.  
Specifically, during wet-stretching water disrupts the intermolecular hydrogen bonds, and the chains are stretched and oriented along the fiber axis. 
As the fiber dries at a fixed length, the intermolecular bonds re-form around the stretched and oriented chains. Upon release, the oriented chains tend to contract, while the re-formed bonds hinder their mobility and contraction.
Consequently, the fiber attains a traction-free state in which the tension of the chain network is balanced by an equal compressive stress, which is locked into the structure during dehydration. 
The term $- \pani \ln \stretch$ is the energy associated with this residual stress.
We emphasize that $\pani$ is not an independent parameter. Rather, it equals the stress in the chain network in the traction-free state, and is therefore determined by the parameters of the chain network. 
In particular, in the case of an isotropic network with chains that are randomly oriented and uniformly distributed,  $\pani = 0$.

Consequently, the true uniaxial stress is
\begin{equation}
    \stress \left(\stretcheb,\stretchen\right) =
    \stressb\left(\stretcheb\right)+\stressn\left(\stretchen\right) - \pani,
    \label{eq:stress}
\end{equation}
where $\stressb=\left(\partial\energyb/\partial\stretcheb\right)\stretcheb$ and $\stressn = \left(\partial\energyn/\partial\stretchen\right)\stretchen $ are the uniaxial stress components due to the intermolecular bonds (first network) and the network of chains (second network), respectively.
The anisotropic term $\pani$ enforces zero stress in the traction free state (i.e.  $ \stress \left( \stretcheb=1, \stretchen=1 \right) =0$).

\subsection{The elasto-plastic response}
The initial linear response of the fiber is governed by the network of intermolecular hydrogen bonds.
Following \citet{Olive2026}, we assume the energy-density of the intermolecular bond network is
\begin{equation}
\energyb\left(\stretcheb\right)=\frac{\E}{2}\ln\left(\stretcheb\right)^{2},
\end{equation}
where $\E$ is the Young's modulus of the elasto-plastic network along the fiber direction. 
Therefore, the true stress is
\begin{equation}
    \stressb=\E\ln\left(\stretcheb\right).
    \label{eq:stressb}
\end{equation}
We point out that $\E = \E \left(\alpha\right)$ depends on the pre-stretch and the corresponding initial alignment of the chains. 

To account for the plasticity of the fiber, which arises from the progressive dissociation of intermolecular bonds, we define the yield surface
\begin{equation}
    \yieldsurface=\stressb-\yieldstress\left(\stretchpb\right),
    \label{eq:yield_surface}
\end{equation}
where 
\begin{equation}
    \yieldstress \left( \stretchpb \right) =\yieldstressf \exp\left(-\hconst \plastic \right),
    \label{eq:sigma_y}
\end{equation}
is the yield stress of a fiber with plasticity that is characterized by $\stretchpb$.
Here, $\yieldstressf > 0$ is the initial yield stress of the virgin silk fiber (i.e. for $\stretchpb=1$), $\hconst \geq 0$ is the exponential decay parameter that accounts for the decrease of the yield stress with plastic deformation, and $\plastic = \plastic \left( \stretchpb \right) \ge 0$ is the plastic multiplier.  
Once most of the bonds break, $\stressb\rightarrow0$ and the fiber response becomes purely entropic. 

To capture the plastic response of the fiber, we note that as long as the stress in the bond network remains below the yield limit (i.e. $\yieldsurface < 0$), the response is purely elastic and the internal plastic stretch $\stretchpb = 1$.
However, once a sufficient load is applied such that $\yieldsurface = 0$, plasticity is triggered.
The condition $\yieldsurface = 0$ is maintained beyond the yield point as plastic strain accumulates.

To determine the evolution of the plastic stretch, we follow the flow rule $\dot\stretchpb = \dot\plastic \stretchpb$, which, with the initial condition $\stretchpb = 1$, yields $\plastic = \ln \stretchpb$ . 
Accordingly, the plastic stretch enters the formulation through $\ln \stretch = \ln \stretcheb + \ln \stretchpb$, and the elasto-plastic network corresponds to the classical one-dimensional elasto-plastic model written in terms of logarithmic strains.
For this model, the plastic stretch is determined from the consistency condition  $\yieldsurface = 0$ (Eq. \ref{eq:yield_surface}) during plastic flow, and the dissipation, $\stressb \dot\plastic \geq 0$, is non-negative, ensuring thermodynamic consistency \cite{simo1998computational}.

\subsection{Elastic chain network}
To determine the stress associated with the network of polypeptide chains, we model the chains as freely jointed chains. To this end, consider a network with $\chains$ chains per unit referential volume, where each chain comprises $\links$ repeat units and has a contour length $\contourlen$. In the undeformed configuration, the end-to-end
vector of the $i$-th chain is $\chainTref^{\left(i\right)} = \chainlenref \dirTref^{\left(i\right)}$, where $\chainlenref = \xi \contourlen$ and $\dirTref^{\left(i\right)}$ are the end-to-end distance and direction, respectively. Here, $0\leq \xi \leq 1$ denotes the ratio between the initial end-to-end distance and the contour length. 

Following common practice, we assume that the chain experiences the
macroscopic deformation gradient $\defgradTen$ such that the deformed
end-to-end vector of the i-th chain is $\chainTcur^{\left(i\right)}=\defgradTen\chainTref^{\left(i\right)}=\chainlencur^{\left(i\right)}\dirTcur^{\left(i\right)}$,
with $\chainlencur^{\left(i\right)}$ and $\dirTcur^{\left(i\right)}$ acting as the deformed end-to-end distance and direction. The stretch ratio of the individual chain is defined as $\rat = \chainlencur/\contourlen$. 

The free energy of a freely-jointed chain is \cite{kuhn&grun42KZ,trel75book,flor53book}
\begin{equation}
    \energy_c = \boltzmann T \links \left(\rat \lang + \ln\left(\frac{\lang\left(\rat\right)} {\sinh\left( \lang \left( \rat \right) \right)} \right) \right),
    \label{eq:energy_chain}
\end{equation}
where $\boltzmann$ is the Boltzmann constant, $T$ is the temperature, and $\lang$ is determined from the Langevin function $\rat = \coth \lang - 1 / \lang$. 
It is convenient to employ the approximation $\lang = \rat \left(3-\rat^2\right) / \left(1-\rat^2\right)$ \citep{cohe91RA}.

Accordingly, the stress associated with a chain is 
\begin{equation}
    \stressc = \frac{\boltzmann T \links }{2 \contourlen \chainlencur}  \left(3 
    \left(\chainTcur \cdot \xh \right)^2 - \chainlencur^2 
    \right) \lang,
    \label{eq:stress_c}
\end{equation}
and the network stress is 
\begin{equation}
    \stressn = \chains \langle \stressc \rangle,
    \label{eq:stress_n}
\end{equation}
where $\langle \stressc \rangle$ denotes the average stress associated with a chain in the network. 
We note that $\langle \stressc \rangle$ has the dimensions of energy, and the multiplication by $\chains$ yields  $\stressn$ in Eq. \ref{eq:stress_n}, which has the dimensions of stress.

\subsection{Integration from the chain to the network level}

To integrate from the chain to the network level and compute $\langle \stressc \rangle$, we employ the micro-sphere integration method \citep{baza&oh86ZAMM}. 
This numerical approach facilitates the integration of chain-level quantities over a unit sphere to determine the overall network response using a discrete set of $m$ orientation vectors $\dirTref^{ \left( i \right)} $.
Each orientation is associated with a weight factor $w^{(i)}$ and a stress $\stressc^{(i)}$.
The weight factors are constrained by  $\sum_{i=1}^{m}w^{(i)} = 1$.

To account for the anisotropy, we define a referential orientation distribution function 
\begin{equation}
    \odf \left(\theta,\odfpar \right) = 4 \sqrt{ \frac{\odfpar}{2\pi} } \frac{ \exp \left( \odfpar \left( \cos \left( 2 \theta \right) + 1 \right) \right)}{\mathrm{erfi}(\sqrt{2\odfpar})},\label{eq:balignment}
\end{equation}
where $\mathrm{erfi} \left( x \right)$ is the well-known imaginary error function, $\theta$ is the angle between the direction of an end-to-end vector $\dirTref$ and the fiber direction $\xh$ (given by $\cos \left( \theta \right) = \dirTref \cdot \xh $), and $\odfpar$ is the alignment parameter. 
The distribution $\odf\left(\theta,\odfpar \right)$ in Eq. \ref{eq:balignment} is axisymmetric about the fiber axes and reduces to the uniform distribution $\odf \rightarrow 1$, in which all directions are equally probable, in the limit  $\odfpar \rightarrow 0$.
Alternatively, as $\odfpar \rightarrow \infty$ all of the chains are aligned along the $\xh$-direction. 
The average of stress on a chain is approximated via
\begin{equation}
    \langle \stressc \rangle = \frac{1}{4\pi} \int_{A} \stressc  \odf \, \d A \approx \sum_{i=1}^{m} \stressc^{\left( i \right)}  \odf^ {\left( i \right)} w^{(i)}.
\end{equation}
In this work, we follow the work of \citet{baza&oh86ZAMM} and choose $m=368$ specific integration directions to capture the anisotropic response of the network.
The network stress is then computed via Eq. \ref{eq:stress_n}.

\newcommand{\Ems}{E_{MS}}
\newcommand{\cE}{c_{E}}
\newcommand{\muyms}{\mu_{y,MS}}
\newcommand{\kmu}{k_{\mu}}
\newcommand{\hms}{h_{MS}}
\newcommand{\ch}{c_{h}}
\newcommand{\xims}{\xi_{MS}}
\newcommand{\kxi}{k_{\xi}}
\newcommand{\binf}{b_{\infty}}
\newcommand{\alphazero}{\alpha_{0}}

\subsection{Dependence of the model parameters on alignment}

The response of the fiber at a given alignment state is described by seven parameters in Table \ref{tab:Model-parameters}. 
In this section, we relate these parameters to the alignment parameter $\alpha$  to obtain general expressions that  can be used to predict the overall fiber response at different alignments. We anchor the relations at the maximum supercontracted (MS) state $\alpha = 0$, which is the natural reference state in the S3I framework. Accordingly, the response of a fiber at any alignment state follows from the parameters of its MS state and a small number of shape coefficients. 

We emphasize that the model parameters should be regarded as effective microstructural parameters. These are identified from the  macroscopic tensile response and represent the average behavior of the networks. Therefore, their physical significance lies mainly in their trends with alignment and across species, rather than in absolute values. 

As previously stated, pre-stretching does not change the primary protein sequence or the composition of the network. Therefore, the chain density $\chains$ and the number of repeat units $\links$ are independent of $\alpha$. 
We note that, according to Eqs. \ref{eq:stress_c}
 and \ref{eq:stress_n}, the chain density $\chains$ and the number of repeat units $\links$ enter the network stress only through the product $\chains \boltzmann T \links$, while the extensibility of the chains is governed by $\xi$. 
Consequently, only this product $\chains \boltzmann T \links$  can be identified from a uniaxial extension test.
The remaining parameters govern largely distinct regimes of the stress-stretch response: $E$ governs the initial slope, $\yieldstressf$ the yield stress, $\hconst$ the post-yield softening, $\xi$ and $\odfpar$ the large-strain stiffening and lock-up. 

The alignment of the amorphous chains reduces the inter-chain spacing and promotes the formation of additional intermolecular bonds \cite{Olive2024}. To first order, we approximate the density of these bonds, and hence the stiffness of the elasto-plastic network, via
 \begin{equation}
     E \left(\alpha\right) = \Ems \left(1+\cE \alpha \right),
     \label{eq:E_alpha}
 \end{equation}
 where $\cE > 0$ is a material parameter corresponding to a specific spider species. 

 The initial yield stress is governed by the cooperative dissociation of these bonds. It increases mildly at low alignments and steeply at high alignment, and therefore we propose the expression
 \begin{equation}
     \yieldstressf \left(\alpha\right) = \muyms \exp\left(\kmu \alpha \right),
     \label{eq:muy_alpha}
 \end{equation}
 where $\kmu > 0$ is a species-related parameter.
 The exponential form also guarantees that $\yieldstressf >0$ for any alignment parameter $\alpha$.

Next, we examine the exponential decay parameter $\hconst$ , which describes how rapidly the yield stress decays as bonds dissociate. In aligned fibers, a larger fraction of the load is transferred to the oriented chains, and the post-yield softening is less pronounced. As a first order approximation, we consider
\begin{equation}
    \hconst \left(\alpha \right) = \hms \left(1+\ch \alpha \right).
    \label{eq:h_alpha}
\end{equation}
We emphasize that the linear dependence of $\hconst$ on the alignment parameter $\alpha$ is intended as an approximation within the experimentally investigated range. 
Its validity is restricted to alignment states satisfying $\hconst\left(\alpha\right) > 0$.

In the entropic network, the pre-stretch extends the  end-to-end distance of the chains, and we describe the evolution of $\xi$ via
\begin{equation}
    \xi \left(\alpha\right) = \xims \exp \left(\kxi \alpha \right),
    \label{eq:xi_alpha}
\end{equation}
where $\kxi > 0$ is a parameter restricted by the physical restriction $\xi < 1$ that controls the sensitivity of the referntial chain extension to the macroscopic alignment.
We note that an affine deformation of the chains by the pre-stretch corresponds to $\xi = \lambdaT \xims = \xims \left(1+\alpha\right)$ (Eq. \ref{eq:stretchT}), which coincides with Eq. \ref{eq:xi_alpha} to first order for $\kxi = 1$. 

Lastly, the chain alignment parameter $\odfpar$ is expected to vanish in the isotropic MS state and increases with $\alpha$. 
In the following, we follow the work of \citet{Olive2024} and consider the saturating relation
\begin{equation}
    \odfpar \left( \alpha \right) = \binf  \left( 1-\exp \left( -\frac{\alpha}{\alphazero} \right) \right),
    \label{eq:b_alpha}
\end{equation}
where $\binf$ is the maximum alignment that can be reached by the amorphous chains and $\alphazero$ is a characteristic alignment parameter.
We note that for the orientation distribution function in Eq. \ref{eq:balignment}, the average $\left< \cos^2 \theta \right>$ increases monotonically with the alignment parameter $\odfpar$, from $1/3$ for an isotropic distribution ($\odfpar\rightarrow 0$ ) to $1$ for chains that are fully aligned with the fiber axis  ($\odfpar\rightarrow \infty$). 
Consequently, $\odfpar$ is related one-to-one to the Hermans orientation factor of the amorphous chains $f= \left(3 \left< \cos^2 \theta \right> -1 \right) / 2 $, which can be measured independently by X-ray diffraction or polarized Raman spectroscopy \cite{plaz&etal12SM,lefe&etal07BJ,Rousseau2004,Yovel2026}.

\begin{table}[t]
    \centering
    \caption{Model parameters and their significance. \label{tab:Model-parameters}}
    \begin{tabular}{ccc}
    \toprule 
     & Parameter & Physical meaning \\
    \midrule
    \midrule 
    \multirow{3}{*}{\makecell[c]{Elasto-plastic\\network}} 
        & $E$       & \makecell[c]{Young's modulus of elasto-plastic network}\\
    \cmidrule{2-3}
        & $\yieldstressf$ & Initial yield stress of the fiber \\
    \cmidrule{2-3}
        & $\hconst$       & \makecell[c]{Exponential decay parameter\\
        governs the decrease of the yield stress with plastic deformation} \\
    \midrule
    \multirow{5}{*}{\makecell[c]{Entropic \\network}} 
       & $\chains$   & \makecell[c]{Density of polypeptide chains (per unit referential volume)} \\
    \cmidrule{2-3}
        & $\links$ & The number of repeat units in a macro-chain \\
    \cmidrule{2-3}
        & $\xi$     & \makecell[c]{Ratio between the initial end-to-end distance and the\\contour length of the polypeptide chains} \\
    \cmidrule{2-3}
        & $\odfpar$       & Alignment parameter of polypeptide chains \\
    \bottomrule
    \end{tabular} 
\end{table}

\subsection{Model assumptions}
Before we demonstrate the ability of the model to capture experimental observations and to provide useful microstructural insights, we remark that the proposed framework relies on several simplifying assumptions.

First, the macroscopic response is decomposed into two networks that are connected in parallel. 
These two networks represent the two mechanisms that take place within the semi-amorphous domains, namely the distortion and dissociation of intermolecular hydrogen bonds and the entropic stretching of the polypeptide chains.  
Since both mechanisms act on the same chains, we assume the two networks experience the same macroscopic stretch and their stresses are additive. 

Second, the $\beta$-sheet nanocrystals are assumed to act as rigid cross-links. 
Mesoscale simulations have shown that nanocrystals of the size found in natural silk are significantly stiffer than the semi-amorphous domains, and therefore their contribution to the overall deformation is limited at small to intermediate strains. 
The nanocrystals become more important near failure \cite{Nova2010}, and their deformation is absorbed into the effective parameters of the model. 
Moreover, since the nanocrystals act as effective cross-links, we expect the end points of the chains to follow the macroscopic deformation, and accordingly the chains are assumed to deform affinely.
Similarly, the load transfer between the crystals and the surrounding semi-amorphous strands, which depends on the local loading condition \cite{Bratzel2012}, is represented on average through the evolution of the parameters of the elasto-plastic network. 

Third, the framework does not include a failure criterion, and therefore it does not predict the stress and strain at rupture. 
Since the strength of silk is governed by the semi-amorphous domains and the nanocrystals \cite{cohen23JMPS,du&etal11AFM,Olive2024}, and depends on the size of the nanocrystals \cite{Nova2010}, the formulation of such a criterion in terms of the properties of both domains, as well as its coupling with the present alignment-dependent framework, is outside the scope of this work. 

Fourth, the framework is formulated for uniaxial tension, which is the primary loading mode of silk fibers in their natural function and in standard mechanical characterization.
In the case of cyclic loading, the plastic stretch remains constant during unloading, which leads to residual deformation and hysteresis, as examined in detail for MS fibers in the work of \citet{Olive2026}.

\section{Model validation: Comparison to experiments}
To validate the proposed framework, the model was compared to three sets of experimental data. 
First, we examine the stress-stretch curve of fibers from different species, as reported by \citet{elic&etal09BMM}, under varying degrees of alignment $\alpha$.
The second set follows the work of \citet{madr&etal16SR} and shifts the stress-stretch curves according to the true alignment parameter $\alphaT$ for fibers produced from the same spider species.
Lastly, we fit the model to data that includes the interspecific alignment parameters $\alphaStar$ reported by \citet{Blamires2023}. 
Since most experimental works report the true stress ($\stress$) as a function of the true strain ($\TrueStrain$), we convert the strain to stretch via  $\stretch = \exp\left(\TrueStrain\right)$.
%In addition, we summarize the model parameters and their significance in Table \ref{tab:Model-parameters} for convenience. 

The model parameters are identified in two steps. In the first step, the stress-stretch curve of the MS fiber of a given species is used to determine the parameters of the MS state, namely $\chains \boltzmann T \links$, $\Ems$, $\muyms$, $\hms$, and $\xims$. In this state, the chains are assumed to be randomly oriented and therefore $\odfpar=0$. 
In the second step, the coefficients $\cE$, $\kmu$, $\ch$, $\kxi$, $\binf$, and $\alphazero$ in Eqs. \ref{eq:E_alpha}-\ref{eq:b_alpha} are determined by fitting the model to curves with $\alpha>0$. 
Consequently, the response of a species at every alignment state is described by a single set of parameters.

In the first set of experiments of \citet{elic&etal09BMM}, the MS state and two additional alignment states are available for each species. We employ all three curves to identify the model parameters, and therefore this set demonstrates the capability of the framework to describe the response of a species across different alignment states with a single set of parameters. 

In the second set of experiments of \citet{madr&etal16SR}, five alignment states are available for \emph{N. inaurata}. Here, the model parameters are identified from three curves ($\alpha=0, 0.30, $ and $0.70$) and the responses at $\alpha=0.15$ and $0.50$ are predicted without further fitting. This set therefore demonstrates the predictive capability of the framework.

The third data set of  \citet{Blamires2023} only reports the response of MS fibers, and therefore only the first step is carried out. 

\subsection{Alignment parameter $\alpha$}
\begin{figure}[t]
    \begin{centering}
        (a)\includegraphics[width=4.6cm]{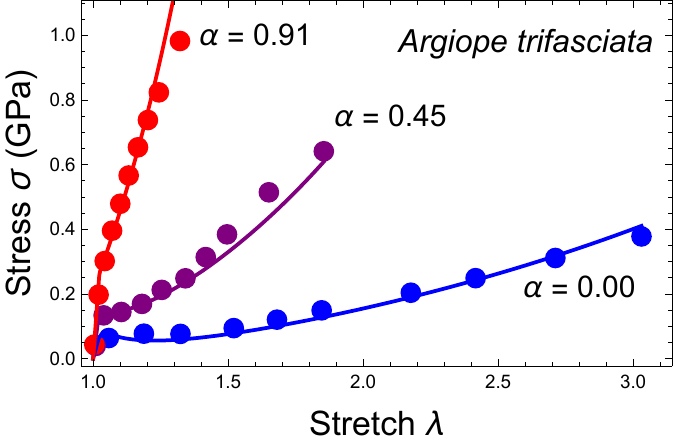}~~
        (b)\includegraphics[width=4.6cm]{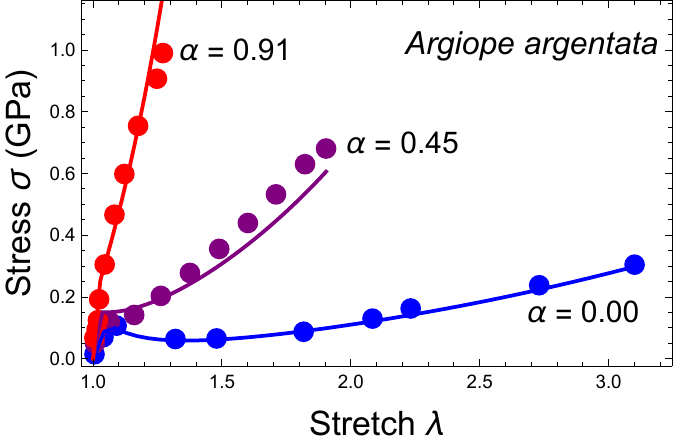}~~
        (c)\includegraphics[width=4.6cm]{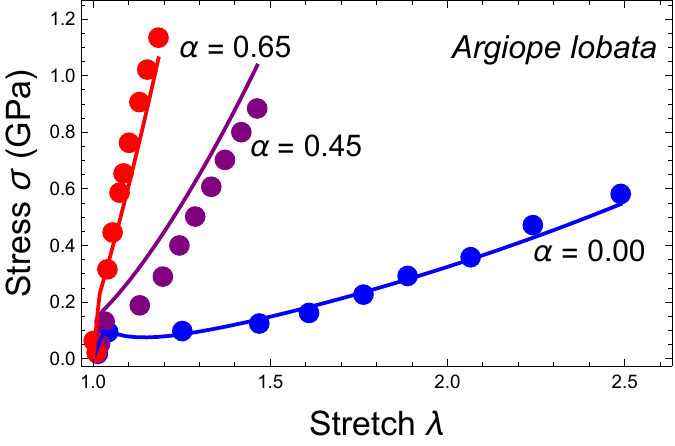}
    \par\end{centering}
    \caption{True stress as a function of stretch for spider silk fibers from (a) \textit{Argiope trifasciata}, (b) \textit{Argiope argentata}, and (c) \textit{Argiope lobata} under uniaxial tension. The circle marks denote the experimental data of \citet{elic&etal09BMM} and the continuous curves are the fitted model responses.}
    \label{fig:alphas}
\end{figure}

We begin by fitting the model to the experimental results of \citet{elic&etal09BMM} on spider silk fibers from different species and under different pre-stretches, characterized by $\alpha$, that are subjected to uniaxial extension.
The true stress as a function of stretch for fibers from  \textit{Argiope trifasciata}, \textit{Argiope argentata}, and \textit{Argiope lobata} are shown in Figs. \ref{fig:alphas}a, \ref{fig:alphas}b, and \ref{fig:alphas}c, respectively.
Here, the circle marks denote the experimental data of \citet{elic&etal09BMM} and the continuous curves correspond to the model responses.

The model parameters and the goodness-of-fit, quantified by the coefficient of determination $R^2$, are summarized in Table \ref{tab:parameters_alpha}. 
The model is in good agreement with the experimental results, with $R^2 \geq 0.917$ for all curves except the response of \emph{A. lobata} at $\alpha = 0.45$ ($R^2 = 0.801$). 

We emphasize once again that the pre-stretching of a fiber does not change the protein chemistry or the network composition, and therefore the chain-density $\chains$ and the number of repeat units $\links$ are constant. 
However, increasing $\alpha$ (and the alignment parameter $\odfpar$) forces the amorphous polypeptide chains to orient along the main fiber axis, thereby reducing inter-chain spacing and motivating the formation of additional intermolecular bonds \cite{Olive2024}. 
The packing of these intermolecular bonds, which dominate the initial elastic response of the fiber, leads to a higher overall stiffness and an increase in the elastic limit.
Accordingly, for all three species, $\cE >0$ and $\kmu > 0$, and $E$ and $\yieldstressf$ increase with $\alpha$. 
At the same time, $\ch < 0$ and the softening of the plastic network becomes less pronounced as a larger fraction of the load is transferred to the oriented chains.
This interpretation is supported by atomistic simulations, which show that the straightening and the alignment of the semi-amorphous strands promote the formation of additional $\beta$-sheet structures and increase the stiffness \cite{Bratzel2012}.

In the entropic network, the chains occupy a longer referential end-to-end distance.
We recall that chains with a longer referential end-to-end distance are stiffer and can experience smaller extensions.
Specifically, a fully stretched chain experiences a stretch $1/\xi$.
Therefore, the pre-stretch gives rise to two effects governed by the entropic network: (1) a more pronounced post-yield stiffening of the fiber and (2) a reduction in the fiber extensibility. 

Interestingly, the coefficients that govern the evolution of the stiffness, the softening, and the end-to-end distance are similar across the three species (see Table \ref{tab:parameters_alpha}). In contrast, the coefficient $\kmu$, which governs the evolution of the yield stress, varies between $0.45$ and $0.94$. This suggests that the effect of alignment on the network of polypeptide chains and on the density of intermolecular bonds is largely universal, whereas the strength of the intermolecular bonds is species-specific. 

\begin{table}[t]
  \centering
  \caption{Model parameters for the spider species shown in Figs. \ref{fig:alphas}a-c. The MS parameters are determined from the response at $\alpha=0$, and the coefficients in Eqs. \ref{eq:E_alpha}--\ref{eq:b_alpha} from the responses of the aligned fibers. The goodness-of-fit is quantified by the coefficient of determination $R^2$.}
  \label{tab:parameters_alpha}
  \vspace{1ex}
  \begin{tabular}{lccc}
    \toprule
     & \textbf{\textit{A. trifasciata}} & \textbf{\textit{A. argentata}} & \textbf{\textit{A. lobata}} \\
    \midrule
    \midrule
    \multicolumn{4}{l}{\textit{MS parameters}} \\
    \hline
    $\chains \boltzmann T \links$ (GPa) & 1.87  & 1.50  & 4.55  \\
    $\Ems$ (GPa)                 & 3.0   & 2.0   & 2.9   \\
    $\muyms$ (GPa)               & 0.085 & 0.110 & 0.095 \\
    $\hms$                       & 6     & 5     & 8     \\
    $\xims$                      & 0.15  & 0.14  & 0.14  \\
    \midrule
    \multicolumn{4}{l}{\textit{Alignment coefficients}} \\
    \hline
    $\cE$        & 2.06  & 2.20  & 2.56  \\
    $\kmu$       & 0.94  & 0.45  & 0.57  \\
    $\ch$        & $-0.66$ & $-0.62$ & $-0.74$ \\
    $\kxi$       & 1.37  & 1.56  & 1.87  \\
    $\binf$      & 3.45  & 1.21  & 1.85  \\
    $\alphazero$ & 3.00  & 0.52  & 1.15  \\
    \midrule
    \multicolumn{4}{l}{\textit{Goodness-of-fit} $R^2$} \\
    \hline
    $\alpha = 0$    & 0.969 & 0.985 & 0.984 \\
    $\alpha = 0.45$ & 0.960 & 0.926 & 0.801 \\
    $\alpha = 0.91$ & 0.917 & 0.934 & --    \\
    $\alpha = 0.65$ & --    & --    & 0.922 \\
    \bottomrule
  \end{tabular}
\end{table}

\subsection{True alignment parameter $\alphaT$}
The pre-stretching process elongates the referential length of the fiber, and therefore reduces its stretch (or strain) at rupture.
However, the work of \citet{madr&etal16SR} demonstrated that a fiber from a specific spider species yields roughly the same absolute lock-up length.
To show this, the true alignment parameter $\alphaT$ was defined and related to the alignment parameter $\alpha$ (see Eq. \ref{eq:alphaT}) .
This parameter enables us to capture the overall response of a fiber at different pre-stretches by "shifting" the stretch at the traction free configuration.

\begin{figure}[t]
    \centering{}
        (a) \includegraphics[width=6.2cm]{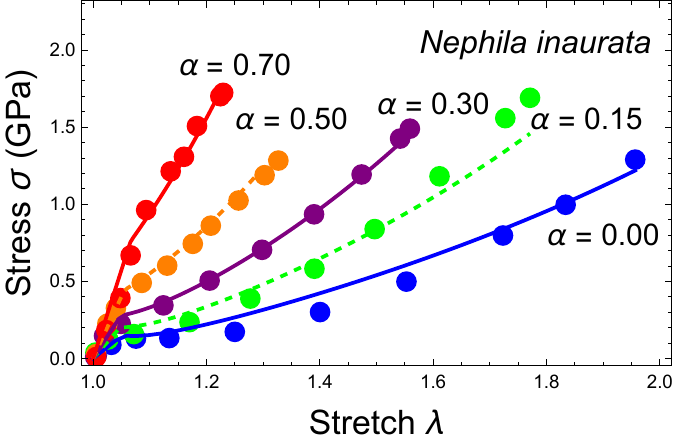}~~
        (b) \includegraphics[width=6.2cm]{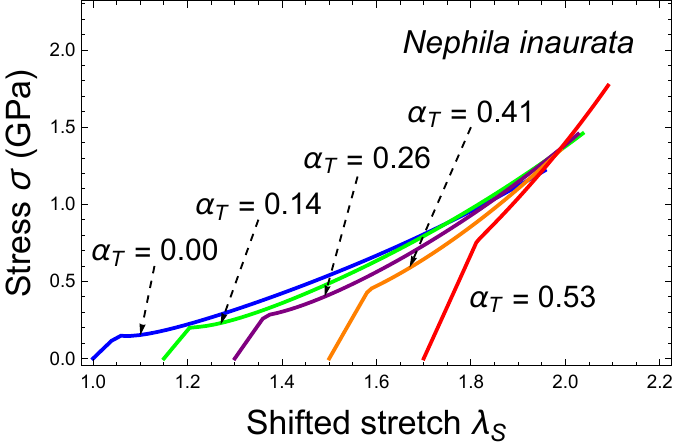}
    \caption{True stress versus stretch response of \textit{Nephila inaurata} spider silk under uniaxial tension. (a) Response at alignment parameters ranging from the MS state ($\alpha = 0$) to the highly  aligned state ($\alpha = 0.70$). The model parameters are identified from the responses at $\alpha = 0, 0.30,$ and $0.70$ (continuous curves) and the responses at $\alpha = 0.15$ and $0.50$ are predicted without further fitting (dashed curves).  (b) Corresponding macroscopic response using the true alignment parameter ($\alphaT$). Experimental data points are taken from \citet{madr&etal16SR}.}
    \label{fig:alphaT}
\end{figure}

\begin{table}[t]
  \centering
  \caption{Model parameters for \textit{N. inaurata}. The MS parameters are determined from the response at $\alpha=0$, and the coefficients in Eqs. \ref{eq:E_alpha}--\ref{eq:b_alpha} from the responses at $\alpha=0.30$ and $0.70$. The goodness-of-fit is quantified by the coefficient of determination $R^2$, where the responses at $\alpha=0.15$ and $0.50$ (marked with $^*$) are predictions.}
  \label{tab:parametersalpha_inaurata}
  \vspace{1ex}
  \begin{tabular}{lcccccc}
    \toprule
    \multirow{2}{*}{MS parameters} & $\chains \boltzmann T \links$ (GPa) & $\Ems$ (GPa) & $\muyms$ (GPa) & $\hms$ & $\xims$ & \\
     & 3.08 & 2.0 & 0.100 & 9 & 0.31 & \\
    \midrule
    \multirow{2}{*}{\makecell[l]{Alignment\\coefficients}} & $\cE$ & $\kmu$ & $\ch$ & $\kxi$ & $\binf$ & $\alphazero$ \\
     & 2.81 & 1.91 & $-1.11$ & 0.88 & 0.64 & 0.24 \\
    \midrule
    \multirow{2}{*}{Goodness-of-fit} & $\alpha$ & 0 & $0.15^*$ & 0.30 & $0.50^*$ & 0.70 \\
     & $R^2$ & 0.975 & 0.963 & 0.998 & 0.991 & 0.984 \\
    \bottomrule
  \end{tabular}
\end{table}

To demonstrate the influence of $\alphaT$ and show the predictive capability of the framework, we consider the experimental results of  \citet{madr&etal16SR}, which uniaxially stretched a silk fiber from \textit{Nephila inaurata} across five alignment parameters, namely $\alpha = 0,0.15,0.3,0.5$ and $0.7$.
As described above, the model parameters are identified from the responses at $\alpha = 0, 0.30, $ and $0.70$, and the responses at $\alpha = 0.15$ and $\alpha=0.50$ are predicted without further fitting. 
Fig. \ref{fig:alphaT}a plots the stress as a function of the stretch according to the experimental data (circle marks) and the model responses  (continuous curves for the states used to identify the model parameters and dashed curves for the predicted states).
The model parameters and the coefficient of determination $R^2$ are listed in Table \ref{tab:parametersalpha_inaurata}.

The model is in excellent agreement with the experimental data used for the parameter identification, with $R^2 \geq 0.975$. 
More importantly, the predicted responses at $\alpha = 0.15$ and $0.50$ are also in great agreement with the experimental data, with $R^2 = 0.963$ and $0.991$, respectively.
This result demonstrates that, once the MS parameters and the alignment coefficients of a species are known, the framework can predict the response of fibers at different alignment states. 

The trends of the model parameters are consistent with those found in the previous section. Specifically, as $\alpha$ increases, the stiffness and the yield stress of the elasto-plastic network increase, the softening becomes less pronounced, and the referential end-to-end distance of the chains increases.  
In addition, the alignment parameter $\odfpar$ saturates at a relatively low alignment. This can be interpreted as follows: the orientation of the amorphous chains in \emph{N. inaurata} is established early in the pre-stretching process, and further pre-stretching mainly motivates the formation of additional  intermolecular bonds and the extension of the chains. 

To demonstrate the merit of the true alignment parameter, we define the "shifted" stretch 
\begin{equation}
    \stretchS = \stretch \lambdaT,
    \label{eq:shifted_stretch}
\end{equation}
and shift the curves, where $\lambdaT$ is computed via $\alphaT$ and $\alpha$ via Eqs. \ref{eq:alphaT} and \ref{eq:stretchT}.  

Fig. \ref{fig:alphaT}b plots the stress as a function of shifted stretch $\stretchS$ for the five fibers with different alignment parameters from \textit{Nephila inaurata}. 
Note that the initial stretch $\lambdaT$ and the yield stretch shift with $\alphaT$, and the mechanical trajectories progressively converge towards a shared deformation path, defined by the limiting stretch.

\subsection{Interspecific parameter $\alphaStar$} 
The alignment parameter $\alpha$ and the true alignment parameter $\alphaT$ capture the microstructure and the overall mechanical response of silk fibers from a single species under different pre-stretches.
In the following, we demonstrate that our model can successfully describe the behavior of silk fibers retrieved from different spider species.
Furthermore, we show that the proposed framework enables one to directly compare the fiber microstructures across these species.
 
To this end, we follow the Spider Silk Standardization Initiative (S3I) \cite{garrote2020application,Blamires2023}, in which all fibers are tested in their maximum supercontracted (MS) state. 
Testing in the MS state ensures a unified baseline for comparison across fibers from different species by relaxing the internal network to its ground state.
Since only MS fibers are considered, only the first step of the identification procedure is carried out, and $\odfpar=0$ is set for all species. 

To characterize the response of the MS fibers across the different species, we employ the fibers extracted from \textit{Argiope aurantia} as a reference and define the interspecific parameter $\alphaStar$  \citep{garrote2020application, Blamires2023}.
Broadly,  $\alphaStar$  represents the shift in true strain required to align the large-strain behavior and lock-up stretch of a fiber from a given species with the reference fiber. 
To shift the stretch, we calculate the interspecific stretch $\lambdaStar$, defined in Eq. \ref{eq:stretchStar}, and compute the shifted stretch 
\begin{equation}
   \stretchS^* = \stretch \lambdaStar.
   \label{eq:shifted_stretchstar}
\end{equation}

\begin{figure}[t]
    \begin{centering}
        (a)\includegraphics[width=6cm]{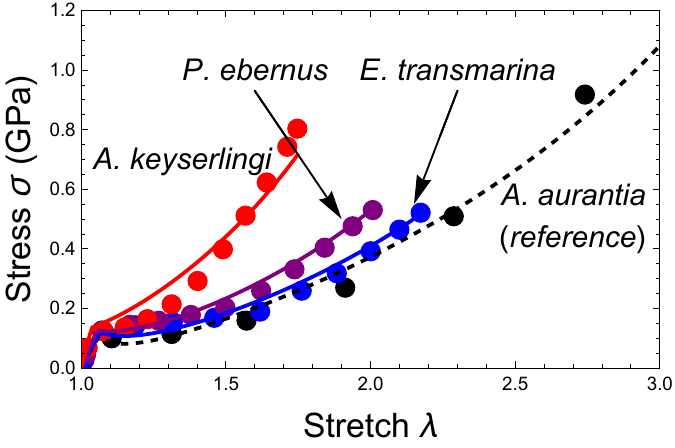}~~
        (b)\includegraphics[width=6cm]{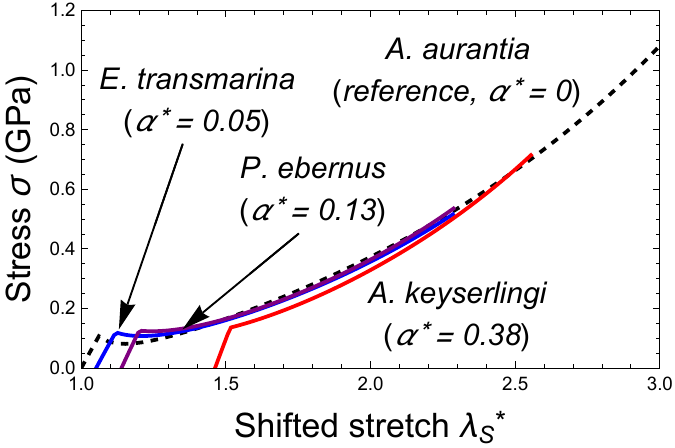}\\
        (c)\includegraphics[width=6cm]{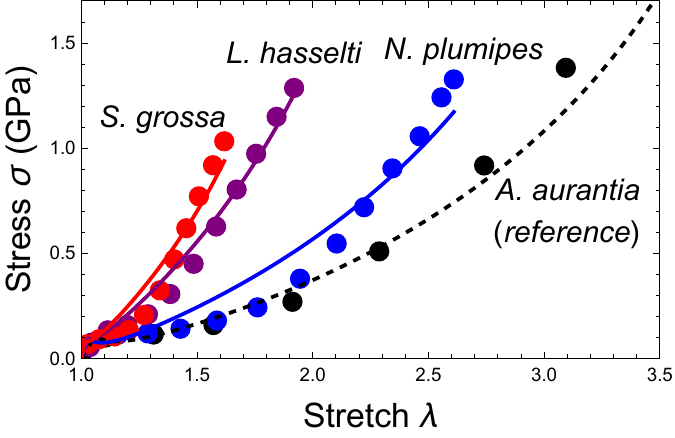}~~
        (d)\includegraphics[width=6cm]{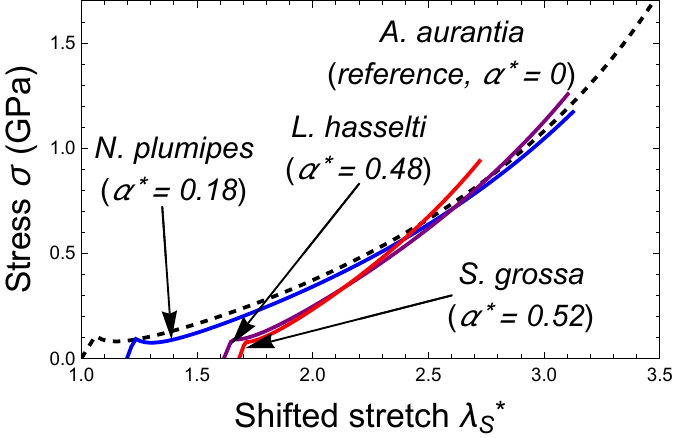}
    \par\end{centering}
    \caption{The stress $\stress$ as a function of the stretch $\stretch$ and the shifted stretch $\stretchS^*$ for species from (a,b) the \emph{Araneidae} family and (c,d) the \emph{Theridiidae} and \emph{Nephilinae} families.
    The experimental data of \citet{Blamires2023}, in which \textit{Argiope aurantia} is used as the reference baseline behavior, is denoted by the circle marks and the continuous curves are the constitutive responses according to the model.}
   \label{fig:alphastar}
\end{figure}

Figs. \ref{fig:alphastar}a and \ref{fig:alphastar}b plot the stress $\stress$ as a function of the stretch $\stretch$ and the shifted stretch $\stretchS^*$ for species from the \emph{Araneidae} family, respectively.
The corresponding plots for species from the \emph{Theridiidae} and \emph{Nephilinae} families are illustrated in Figs. \ref{fig:alphastar}c and \ref{fig:alphastar}d.
The circle marks denote the experimental findings of \citet{Blamires2023} and the continuous curves are the fitted model responses.

The model parameters and the goodness-of-fit, quantified by the coefficient of determination $R^2$, are shown in Table \ref{tab:alphastarpars}.
We note that to achieve the maximum MS state, the fibers are placed in an aqueous bath.
The diffusion of water molecules promotes the dissociation of intermolecular bonds, which in turn provides the chains with mobility.
As a result, the chains occupy a more random distribution of chain orientations \cite{madurga2015persistence,cohe&etal21BMM,cohe&eise22PRL}.
Upon dehydration, the intermolecular bonds reform and fix the conformation of the chains.
This process results in fibers with chains that are more disordered and are under a lesser "pre-stretch" \cite{Olive2024}.
To capture this effect, we assume that in MS fibers $\odfpar = 0$ and the chains experience a slight pre-stretch, accounted for via $\xims$.

We find that the model is in great agreement with the experimental data, as evident by $R^2 \geq 0.942$.
Furthermore, as shown in the works of \citet{garrote2020application} and \citet{Blamires2023}, once an appropriate shift $\alphaStar$ is used to compute the shifted stretch $\stretchS^*$ (Eq. \ref{eq:shifted_stretchstar}), all curves progressively converge towards the baseline response of MS fibers from \textit{Argiope aurantia}.

\begin{table}[t]
  \centering
 \caption{Model parameters for supercontracted silk fibers from different spider species. The parameters correspond to the MS parameters in Eqs. \ref{eq:E_alpha}--\ref{eq:b_alpha}, and in all cases the alignment parameter $\odfpar = 0$. The goodness-of-fit is quantified by the coefficient of determination $R^2$.}
  \label{tab:alphastarpars}
  \vspace{1ex}
  \begin{tabular}{cccccc|c}
    \toprule
    $\alpha^*$ & $\Ems$ (GPa) & $\muyms$ (GPa) & $\hms$ & $\chains \boltzmann T \links$ (GPa) & $\xims$ & $R^2$ \\
    \midrule
    \midrule
    \multicolumn{7}{l}{\textbf{\textit{Araneidae}}} \\
    \midrule
    \multicolumn{7}{c}{\textbf{\textit{Argiope aurantia}}} \\
    \hline
    0.00 & 1.5 & 0.090 & 8  & 1.80 & 0.23 & 0.967 \\
    \midrule
    \multicolumn{7}{c}{\textbf{\textit{Eriophora transmarina}}} \\
    \hline
    0.05 & 1.6 & 0.100 & 5  & 1.14 & 0.29 & 0.978 \\
    \midrule
    \multicolumn{7}{c}{\textbf{\textit{Plebs ebernus}}} \\
    \hline
    0.13 & 2.9 & 0.105 & 4  & 1.05 & 0.33 & 0.988 \\
    \midrule
    \multicolumn{7}{c}{\textbf{\textit{Argiope keyserlingi}}} \\
    \hline
    0.38 & 3.1 & 0.110 & 3  & 1.25 & 0.40 & 0.951 \\
    \midrule
    \multicolumn{7}{l}{\textbf{\textit{Theridiidae and Nephilinae}}} \\
    \midrule
    \multicolumn{7}{c}{\textbf{\textit{Nephila plumipes}}} \\
    \hline
    0.18 & 3.1 & 0.085 & 12 & 2.07 & 0.26 & 0.951 \\
    \midrule
    \multicolumn{7}{c}{\textbf{\textit{Latrodectus hasselti}}} \\
    \hline
    0.48 & 3.3 & 0.070 & 13 & 2.08 & 0.37 & 0.981 \\
    \midrule
    \multicolumn{7}{c}{\textbf{\textit{Steatoda grossa}}} \\
    \hline
    0.52 & 4.0 & 0.060 & 15 & 1.45 & 0.46 & 0.942 \\
    \bottomrule
  \end{tabular}
\end{table}

The model parameters in Table \ref{tab:alphastarpars} reveal a clear trend: an increase in $\alphaStar$ corresponds to fiber networks with chains that are under a higher initial pre-stretch $\xims$.
As discussed by \citet{Olive2024}, maintaining a higher referential pre-stretch requires the formation of additional intermolecular bonds to counteract the entropic forces aiming to shorten the chain into a more energetically favorable conformation. 
As a result, we find that the parameter $\Ems$, which is proportional to the density of intermolecular bonds, increases.

The yield stress $\muyms$ and the exponential decay parameter $\hms$, which accounts for the  softening due to bond dissociation, exhibit different trends in fibers retrieved from spiders in the \textit{Araneidae} family and the \textit{Theridiidae} and \textit{Nephilinae} families.
The differences can stem from various factors, which include different protein sequences, strength of intermolecular bonds, and affinity to form bonds.

It is highlighted that the proposed framework can be used to compare between the microstructure of different species. 
For example, a comparison of the model parameters of fibers from \textit{Argiope aurantia} and \textit{Steatoda grossa} reveals that the latter is made of a network of chains under a higher initial stretch ($\xims=0.46$ compared with $0.23$), which limits its extensibility, and suggests a denser network of intermolecular bonds ($\Ems=4.0$ compared with $1.5\,\mathrm {GPa}$) that dissociates more rapidly ($\hms=15$ compared with $8$).

\section{Conclusions}
In this work, we propose a unified framework to characterize the mechanical response of spider silk fibers subjected to uniaxial extension.
The model is based on the decoupling of the macroscopic behavior into an elasto-plastic network, which accounts for the plastic deformation mechanisms such as the distortion and dissociation of intermolecular bonds, and an entropic network, governed by the stretching of amorphous polypeptide chains.
The model parameters are physically-based and related to the fiber microstructure.

The model is validated across a wide range of experimental results.
First, we fit the model to fibers from three different spider species that experience different pre-stretches, characterized by the alignment parameter $\alpha$.
Recall that pre-stretch is a two-stage process: first the fiber is hydrated until the maximum supercontracted state is reached, and then stretched and allowed to dehydrate under tension. 

Next, we examine fibers retrieved from a specific spider species (\textit{Nephila inaurata}) that are pre-stretched and subjected to uniaxial extension.
We show that shifting the stress-stretch curves according to the true alignment parameter $\alphaT$ leads to the same lock-up stretch, which is governed by the referential end-to-end distance of the polypeptide chains $\xi$. 
In these two experimental procedures, the fiber composition does not change as a result of the pre-stretch and therefore the chain-density and the number of repeat units along a chain remain the same.
However, dehydration under pre-stretch induces chain alignment in the entropic network and motivates the formation of intermolecular bonds, which leads to an increase in the Young's modulus and the yield stress of the elasto-plastic network.
The fitted model parameters capture these effects, and therefore highlight the microstructural changes.

Furthermore, we propose relations between the model parameters and the alignment parameter $\alpha$, which are anchored at the MS state. 
These relations enable us to describe the response of a species at all alignment states with a single set of parameters, comprising the parameters of the MS state and six alignment coefficients.
Importantly, the relations enable the prediction of the response at alignment states that were not used in the parameter identification, as demonstrated for \emph{N. inaurata}. 

Lastly, the model is used to show that supercontracted fibers extracted from different spider species exhibit a universal response, governed by an interspecific parameter $\alphaStar$ which can be translated to a shifted stretch.
Comparison of the behavior of fibers from seven different species reveals a universal global trend.
Our model captures the experimental results and demonstrates the universal behavior. 

The merit of this framework is three-fold.
First, the generality of the model allows to capture the response of silk fibers comprising a wide range of microstructures (or protein sequences).
Second, the model parameters shed light and quantify the influence of pre-stretch on the overall response of silk fibers. 
Specifically, higher pre-stretches lead to a higher alignment, a higher initial chain stretch, and an increase in the density of intermolecular bonds. 
Thirdly, the framework enables direct comparison of the fiber microstructures across different species and enables the prediction of the response at different alignment states.
Accordingly, this work provides a deeper understanding of the governing mechanisms behind the biological variability and the deformation of silk fibers and paves the way towards the design of spider silk fibers with target properties and responses.

\paragraph{Acknowledgments} 
NC and RO: This research was supported by The Israel Science Foundation (grant No. 825/26).
JPR and GVG thank the Ministerio de Ciencia e Innovaci\'{o}n (Spain) (grant PID2023-152058OB-I00), by Comunidad de Madrid (Spain) (grants MINA-CM P2022-BMD-7236 and TecNanoBio TEC-2024/TEC-158) and by the European Union's EIC-Pathfinder Programme, under the projects THOR (Grant Agreement number 101099719) and ISOS (Grant Agreement number 101130454).

\bibliographystyle{biochem}
\bibliography{SC_bib}

\end{document}